\documentclass[aps,pra,reprint,groupedaddress,nofootinbib,amsmath,amssymb,floatfix]{revtex4-2}
\usepackage{graphicx,bm,xcolor,tikz}
\usetikzlibrary{arrows.meta}
\definecolor{sea}{HTML}{175579}
\definecolor{rust}{HTML}{B94623}
\usepackage[colorlinks=true,linkcolor=sea,citecolor=sea,urlcolor=sea]{hyperref}
\newcommand{\av}[1]{\langle #1\rangle}
\newcommand{\Zop}{\hat Z}
\newcommand{\Xop}{\hat X}
\newcommand{\Yop}{\hat Y}
\newcommand{\four}{\mathrm{four}}
\newcommand{\two}{\mathrm{two}}
\newcommand{\supp}{\operatorname{supp}}
\newcommand{\Neel}{N\'eel}
\begin{document}

\title{Boundary and gate dependence of the dephasing response in kicked Ising circuits}
\author{Longhui Shen}
\email{shenlonghui@wsyu.edu.cn}
\affiliation{Basic Science Department, Wuchang Shouyi College, Wuhan 430064, China}
\author{Fangzhou Jin}
\affiliation{Basic Science Department, Wuchang Shouyi College, Wuhan 430064, China}

\begin{abstract}
Weak dephasing can either enhance or suppress the staggered magnetization remaining after a kicked Ising quench. Here we determine what controls the sign of this linear response for a \Neel{} state on a square lattice subject to independent Pauli errors after each gate. After three kicks, the local response at any spin depends on at most 13 sites, so counting boundary and interior neighborhoods yields the exact lattice-size dependence of the spatial mean. When each transverse rotation is decomposed into two Hadamard gates flanking a phase rotation, the spatial mean reverses sign between open $8\times8$ and $10\times10$ lattices because dephasing between the Hadamards acts as an effective transverse fault and overwhelms two nearly canceling bulk sublattice contributions. Replacing that sequence with a direct transverse rotation restores a positive bulk response at the same rotation angles and total single-qubit error weight. To distinguish genuine sign reversals from numerical artifacts near a cancellation, we derive deterministic truncation bounds on the response derivatives during backward Pauli propagation. These bounds resolve the three-kick boundary crossover and, for a second parameter set, establish a positive dephasing response after five kicks on both 100- and 144-spin open lattices.
\end{abstract}
\maketitle

\section{Introduction}

A phase flip does not alter the longitudinal magnetization of a spin at the instant it occurs, yet a subsequent transverse rotation converts the resulting phase shift into a change in longitudinal population. Depending on the phase accumulated before readout, that perturbation can leave the spin either closer to or farther from its initial orientation. In an interacting many-body circuit where errors may strike any gate, a natural question arises: what determines which sign survives in a macroscopic observable?

This question bears directly on digital simulations of quantum magnets~\cite{Lloyd1996,Georgescu2014,Smith2019,Kim2023}, where observables are measured on finite lattices after compiling the target evolution into elementary gates. Recent digital studies of driven spin systems range from time-crystalline order to simulations of two-dimensional Floquet dynamics~\cite{Ippoliti2021,Mi2022,Eckstein2024}. Error-mitigation protocols rely on how such observables drift with noise strength~\cite{Temme2017,LiBenjamin2017,vandenBerg2023,Cai2023}. The noise dependence is also central to data-driven mitigation and noise-model-based corrections to quantum simulations~\cite{Strikis2021,Bultrini2023,Vovrosh2021}, whose sampling overhead can impose fundamental restrictions~\cite{Takagi2022,Quek2024}. Whenever dephasing dominates, the gate basis itself becomes physically consequential~\cite{Aliferis2008,Puri2020,Gautier2023,Reglade2024}: a phase flip occurring between two Hadamard gates acts about a different axis in the logical evolution than one occurring after the pair.

Here we examine this interplay for a square lattice initialized in a \Neel{} state. At the angles considered below, weak dephasing enhances the staggered magnetization after three kicks on small open squares, whereas on larger squares the very same noise suppresses it. We trace this sign reversal to a competition between a strongly positive open-boundary layer and a negative bulk mean. In the bulk, the leading contributions from two-qubit gates have opposite signs on the two sublattices and largely cancel, leaving the spatial mean highly sensitive to how the transverse rotation is compiled. Counting the distinct local environments gives the exact dependence on lattice size, while matching the total single-qubit error weight isolates the pure effect of gate decomposition.

A near-canceling response also creates a subtle numerical hazard. Tensor networks and sparse Pauli expansions now permit direct comparisons with large kicked Ising experiments~\cite{Tindall2024,Liao2023,Begusic2024,BegusicChan2025}. Pauli propagation naturally incorporates local noise during backward operator evolution~\cite{Shao2024,Schuster2025,Angrisani2026,GonzalezGarcia2025}. Near a cancellation, however, a tiny truncation error in the magnetization can dwarf the genuine noise-induced drift; in our $10\times10$ example, uniform truncation even flips the response back to the positive sign seen on smaller lattices. Exploiting the exact product state produced by the first kick, we bound the truncation error in the noise derivatives directly, providing both an independent test of the boundary mechanism and a deterministic check on the sign once exact evaluation on the full causal neighborhood becomes impractical.

\section{Circuit and observable}
\label{sec:model}

Kicked Ising systems in one dimension provide well-studied settings for Floquet dynamics and quantum chaos~\cite{Akila2016,Bertini2018}. On an $L\times L$ square lattice of $n=L^2$ spins, a single Floquet kick applies nearest-neighbor Ising couplings followed by uniform transverse and longitudinal rotations,
\begin{equation}
 U=e^{-i\theta_z\sum_q\Zop_q/2}
   e^{-i\theta_x\sum_q\Xop_q/2}
   \prod_{\langle ab\rangle}e^{-i\theta_J\Zop_a\Zop_b/2},
 \label{eq:step}
\end{equation}
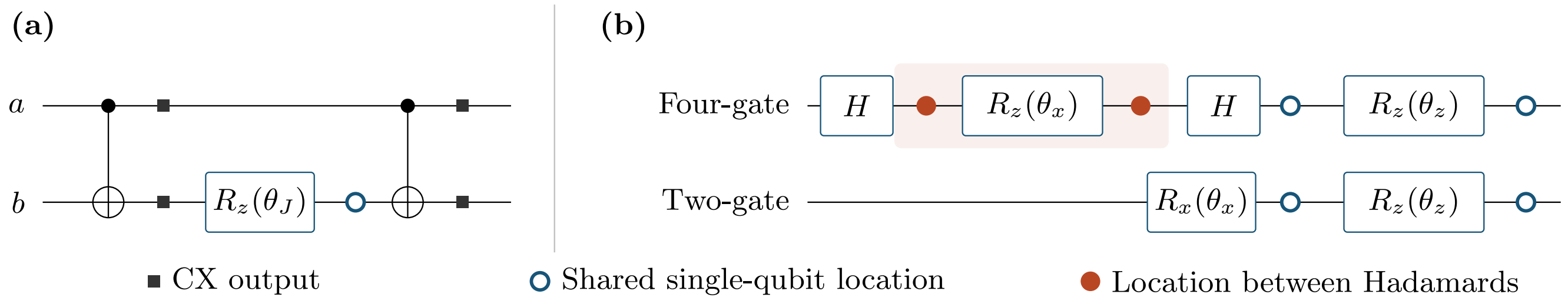
\begin{figure*}[t]
\centering
\resizebox{0.98\textwidth}{!}{%
\begin{tikzpicture}[
 font=\small,gate/.style={draw=sea,fill=white,minimum width=7.5mm,minimum height=6.2mm,inner sep=2pt,rounded corners=1pt},
 common/.style={circle,draw=sea,fill=white,line width=1pt,inner sep=1.8pt},
 extra/.style={circle,draw=rust,fill=rust,inner sep=1.9pt},
 cx/.style={rectangle,fill=black!80,inner sep=1.8pt}]
\node[anchor=west] at (-.45,1.82) {\textbf{(a)}};
\node[anchor=west] at (5.65,1.82) {\textbf{(b)}};
\draw[black!25] (5.30,-.52)--(5.30,2.05);
\foreach \y/\q in {1/a,0/b}{
 \draw (0,\y) node[left=2pt] {$\q$} -- (4.85,\y);
 \foreach \x in {1.25,4.35} {\node[cx] at (\x,\y) {};}
}
\foreach \x in {.68,3.78}{
 \draw (\x,1)--(\x,-.16);
 \fill (\x,1) circle(2.1pt);
 \draw (\x,0) circle(.16);
}
\node[gate] at (2.25,0) {$R_z(\theta_J)$};
\node[common] at (3.24,0) {};
\draw[fill=rust!8,draw=none,rounded corners=2pt] (8.82,.56) rectangle (11.66,1.44);
\foreach \y/\name in {1/Four-gate,0/Two-gate}{
 \draw (7.92,\y) node[left=2pt]{\name} --(15.72,\y);
 \node[common] at (12.92,\y) {};
 \node[gate,minimum width=1.45cm] at (14.20,\y) {$R_z(\theta_z)$};
 \node[common] at (15.36,\y) {};
}
\node[gate] at (8.43,1) {$H$};
\node[gate,minimum width=1.45cm] at (10.25,1) {$R_z(\theta_x)$};
\node[gate] at (12.23,1) {$H$};
\node[gate] at (12.00,0) {$R_x(\theta_x)$};
\foreach \x in {9.15,11.37} {\node[extra] at (\x,1) {};}
\node[cx,label=right:{CX output}] at (1.15,-.82) {};
\node[common,label=right:{Shared single-qubit location}] at (5.15,-.82) {};
\node[extra,label=right:{Location between Hadamards}] at (10.85,-.82) {};
\end{tikzpicture}}
\caption{\label{fig:circuit}Error locations in one kick. (a) Each Ising bond carries five error locations, including both outputs of each CX. (b) After all bonds, each site undergoes one of the two equivalent single-qubit rotation sequences shown in chronological order from left to right; a phase flip at either filled circle acts as a transverse flip immediately after the second Hadamard.}
\end{figure*}

where $\Xop_q$, $\Yop_q$, and $\Zop_q$ are Pauli operators, and the full circuit repeats $U$ a total of $M$ times. Unless stated otherwise, we take open boundaries, $M=3$, and $(\theta_J,\theta_x,\theta_z)=(0.30,0.35,0.15)$ in radians. Starting from a computational-basis state with spins $\sigma_q=\pm1$ along $z$, we measure the overlap with the initial spin pattern,
\begin{equation}
 \hat m=\frac{1}{n}\sum_q \hat m_q,\qquad
 \hat m_q=\sigma_q\Zop_q,
 \label{eq:magnet}
\end{equation}
which reduces to the staggered magnetization for the \Neel{} state $\sigma_q=(-1)^{x_q+y_q}$. Labeling the $\sigma_q=+1$ and $-1$ sublattices $A$ and $B$, respectively, we call the response positive when weak noise increases $\av{\hat m}$ above its noiseless value at the same readout time.

Figure~\ref{fig:circuit} defines the gate decomposition and all error locations. Each Ising bond is compiled as two controlled-$X$ (CX) gates separated by $R_z(\theta_J)$ on the target, with the smaller coordinate along the bond serving as the control on an open square; horizontal bonds precede vertical bonds, and even starting coordinates precede odd ones in each direction. For the single-qubit layer, the four-gate sequence applies $H$, $R_z(\theta_x)$, $H$, and $R_z(\theta_z)$ in chronological order, whereas the two-gate sequence applies $R_x(\theta_x)$ followed by $R_z(\theta_z)$ directly. Both implementations realize Eq.~\eqref{eq:step} identically in the absence of noise. The physical realization and error cost of these rotations can nevertheless be hardware dependent, as illustrated by virtual $Z$ gates in superconducting circuits~\cite{McKay2017}.

Stochastic Pauli noise models are motivated by noise-tailoring techniques~\cite{Wallman2016,Hashim2021} and protocols for characterizing Pauli errors~\cite{Harper2020,Flammia2020}. Immediately after each gate, every participating qubit independently experiences a Pauli error at location $s$ with total probability $p w_s$, where $p$ is the base error probability, each CX output carries unit weight, and, unless varied explicitly, every single-qubit gate (including the bond rotation $R_z(\theta_J)$) carries weight $w=0.10$. The channel probabilities at $s$ take the biased form
\begin{equation}
 p_X=p_Y=\frac{p w_s}{2(1+\eta)},\qquad
 p_Z=\frac{\eta p w_s}{1+\eta},
 \label{eq:noise}
\end{equation}
with a uniform bias $\eta$ across all gates, interpolating from isotropic depolarizing noise at $\eta=1/2$ to pure dephasing as $\eta\to\infty$.

For any observable $\hat O$, denote its noisy expectation by $O(p,\eta)$, its noiseless value by $O_0$, and the shift from $O_0$ induced by inserting a single Pauli operator $a\in\{X,Y,Z\}$ at location $s$ in an otherwise ideal circuit by $D_s^a$. To first order in $p$, only single-fault insertions contribute, and the transverse and dephasing responses are
\begin{equation}
 T=\frac12\sum_s w_s(D_s^X+D_s^Y),\qquad
 Z=\sum_s w_s D_s^Z .
 \label{eq:axes}
\end{equation}
The initial slope at fixed bias is therefore
\begin{equation}
 S(\eta)=\left.\frac{\partial O(p,\eta)}{\partial p}\right|_{p=0}
        =\frac{T+\eta Z}{1+\eta}.
 \label{eq:slope}
\end{equation}
Whenever $T$ and $Z$ have opposite signs, the linear drift vanishes at the positive cancellation bias $\eta^\ast=-T/Z$. Below we write $Z_q$ for the dephasing response of $\hat m_q$ (which already incorporates the initial sign $\sigma_q$ on sublattice~$B$) and $Z(L)$ for its spatial mean over an $L\times L$ lattice.

The sign of each elementary contribution has a transparent physical meaning. Evolving $\hat O$ backward in the Heisenberg picture to location $s$ and splitting the resulting operator into parts that commute and anticommute with $\Zop_s$ yields
\begin{equation}
 D_s^Z=-2\av{\hat O_s^\perp}_s ,
 \label{eq:coherence}
\end{equation}
where $\hat O_s^\perp$ is the anticommuting component and the expectation value is taken in the ideal forward state at $s$. A phase flip thus increases the final magnetization whenever the coherence it inverts was contributing negatively to the noiseless readout.

\section{Origin of the sign change}
\label{sec:physics}

\subsection{Local response and the open boundary}

Causal constraints on operator spreading are central to many-body dynamics~\cite{Bravyi2006,Nahum2018} and have also been exploited in mitigating errors in local circuit observables~\cite{Tran2023}. At fixed depth, the spatial range of the dephasing response is strictly limited by operator spreading. The final longitudinal rotation commutes with $\Zop_q$, while backward propagation through the final transverse rotation generates a $\Yop_q$ component that the preceding Ising bonds can dress with $\Zop$ factors on nearest neighbors. Because all remaining bonds in that Ising layer commute with those $\Zop$ factors, extending the support by another lattice spacing requires passing through another transverse rotation. At the input end of the circuit, the first Ising layer acts on a computational-basis state and contributes only a global phase.

The same causal constraint holds for a single phase error inside an Ising bond, since commuting it to the bond output produces one of the diagonal operators $\Zop_a$, $\Zop_b$, or $\Zop_a\Zop_b$. Consequently, at $M=3$ the entire dephasing response $Z_q$ is strictly determined by the spins within Manhattan distance two of $q$: a 13-spin diamond in the bulk, or its truncated restriction near an open edge or corner. Evaluating the ideal and single-fault expectations on these small neighborhoods yields exact values of $Z_q$ and their spatial mean $Z(L)$.

\begin{figure*}[t]
\centering
\includegraphics[width=\textwidth]{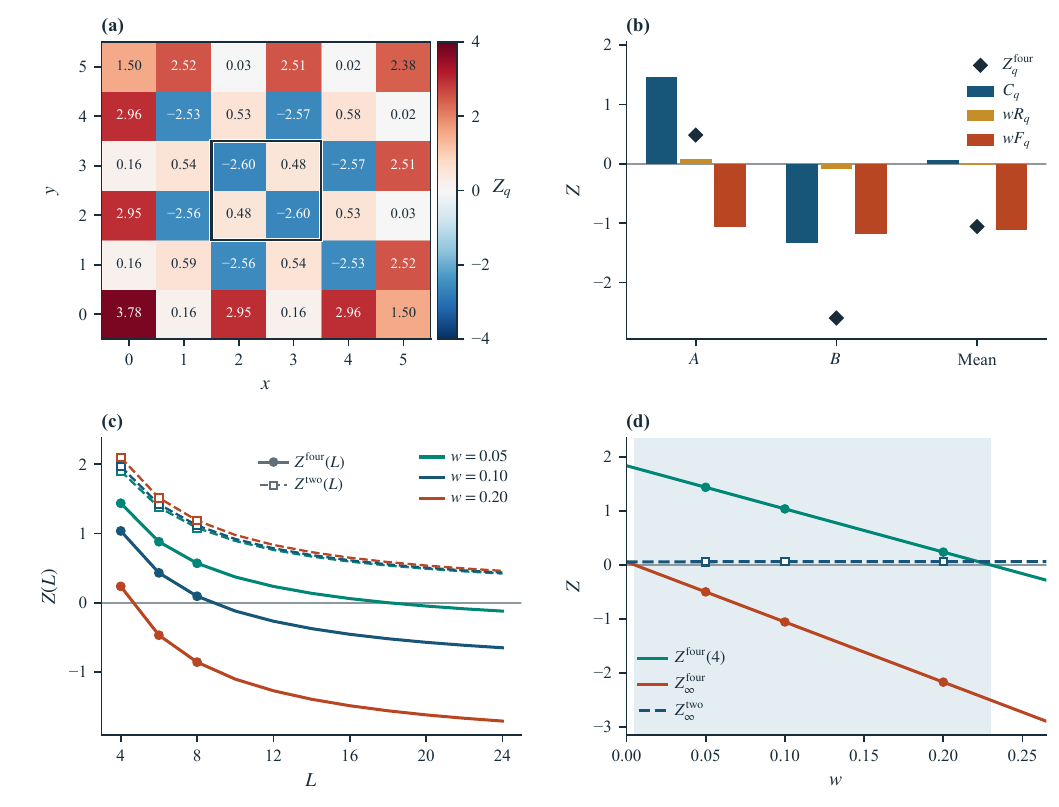}
\caption{\label{fig:local}Dephasing response after three kicks from the \Neel{} state.
(a) Local responses $Z_q$ versus lattice coordinates $(x,y)$ on an open $6\times6$ square for the four-gate sequence at $w=0.10$; the outlined interior sites have complete 13-spin neighborhoods.
(b) Decomposition of the bulk dephasing response $Z$ on sublattices $A$ and $B$ and their spatial mean into CX outputs ($C_q$), shared single-qubit error locations ($w R_q$), and the two locations between Hadamards ($w F_q$), with diamonds marking their sum $Z_q^{\four}$ (equal to $Z_\infty^{\four}$ for the mean).
(c) Lattice-size dependence of the spatial mean $Z(L)$ versus side length $L$ for the four-gate sequence $Z^{\four}(L)$ (solid curves, filled circles) and two-gate sequence $Z^{\two}(L)$ (dashed curves, open squares) at $w=0.05$, $0.10$, and $0.20$. Symbols show direct neighborhood sums at $L=4,6,8$, and curves follow Eq.~\eqref{eq:size} at even $L$.
(d) Weight dependence of the four-gate $4\times4$ response $Z^{\four}(4)$ and bulk means $Z_\infty^{\four}$ and $Z_\infty^{\two}$ as a function of the common single-qubit weight $w$ when every single-qubit gate carries weight $w$ in both implementations; shading marks the window in which the four-gate sequence has opposite signs at $L=4$ and in the bulk.}
\end{figure*}

As Fig.~\ref{fig:local}(a) illustrates, several sites along the open perimeter carry large positive responses, and their influence on the spatial mean can be isolated exactly. Partition any even $L\times L$ square ($L\ge4$) into four $2\times2$ corner blocks, two strips along each edge between the corners, and the remaining $(L-4)\times(L-4)$ interior, with class averages $Z_{\mathrm{cor}}$, $Z_{\mathrm{out}}$, $Z_{\mathrm{in}}$, and $Z_\infty$, respectively. Because every strip contains an even number of sites, lengthening it by two sites appends one $A$ spin and one $B$ spin with identical local bond orientations; meanwhile the corner geometries are fixed and every interior site has the full 13-spin neighborhood. Each class average is therefore strictly independent of $L$ once that class appears.

Summing over the four classes gives the exact identity
\begin{align}
 L^2 Z(L)={}&(L-4)^2Z_\infty+16 Z_{\mathrm{cor}}\nonumber\\
   &+4(L-4)(Z_{\mathrm{out}}+Z_{\mathrm{in}}),
 \label{eq:count}
\end{align}
or equivalently
\begin{equation}
 Z(L)=Z_\infty+\frac{a}{L}+\frac{b}{L^2},
 \label{eq:size}
\end{equation}
where the $1/L$ perimeter and $1/L^2$ corner terms reflect the finite causal radius at fixed depth. For the four-gate sequence at $w=0.10$, we obtain $Z_\infty\simeq-1.057$, $a\simeq10.042$, and $b\simeq-6.661$. As shown in Fig.~\ref{fig:local}(c), the positive boundary layer outweighs the negative bulk on small lattices, leaving $Z(8)\simeq0.0943$ as the last positive even size and $Z(10)\simeq-0.1193$ as the first negative one, even though none of the local environments change with $L$.

\subsection{Sublattice cancellation}

The four-gate and two-gate compilations differ specifically in where single-qubit phase flips can enter. An error after the second Hadamard acts at the same point in the ideal evolution as an error after a direct $R_x(\theta_x)$, and the final $R_z(\theta_z)$ is common to both circuits. Between the two Hadamards, however, a $\Zop$ error commutes through $R_z(\theta_x)$ and is rotated by the second Hadamard into an $\Xop$ fault, probing a different spin component altogether.

Separating the local response into the contribution $C_q$ from CX outputs, the unit-weight sum $R_q$ over all shared single-qubit error locations (including $R_z(\theta_J)$ inside each bond), and the unit-weight sum $F_q$ from the two locations between Hadamards in each kick, Eq.~\eqref{eq:axes} gives
\begin{equation}
 Z_q^{\two}=C_q+w R_q,\qquad
 Z_q^{\four}=C_q+w R_q+w F_q .
 \label{eq:decomp}
\end{equation}
Figure~\ref{fig:local}(b) reveals why the intervening term $w F_q$ reverses the bulk sign. In the bulk, the CX contributions on sublattices $A$ and $B$ are $+1.454$ and $-1.340$, respectively, so they nearly cancel in the spatial mean ($+0.057$), and the shared single-qubit gates add only $+0.002$ at $w=0.10$. By contrast, the two locations between Hadamards contribute $-1.057$ on $A$ and $-1.175$ on $B$, reinforcing one another across both sublattices and driving the bulk mean negative. Along the open edge, missing Ising neighbors upset this CX cancellation, raising the class-averaged $C_q$ to $+1.837$ in the corner blocks and $+2.197$ on the outer edge strips while $w F_q$ stays near $-0.93$ at $w=0.10$, producing the positive perimeter averages $Z_{\mathrm{cor}}\simeq1.037$ and $Z_{\mathrm{out}}\simeq1.412$ alongside $Z_{\mathrm{in}}\simeq-1.015$.

The asymmetry between $A$ and $B$ originates from the longitudinal field $\theta_z$: flipping all spins leaves the Ising bonds and transverse rotation invariant while reversing $\theta_z$, so at $\theta_z=0$ the two bulk neighborhoods become symmetry-equivalent (including the sign $\sigma_q$ in $\hat m_q$). Even at $\theta_z=0$, the four-gate response remains negative in the bulk and positive at $L=4$; thus sublattice cancellation governs the acute sensitivity to gate compilation at nonzero $\theta_z$, while the open boundary alone can drive a size reversal even when both sublattices respond identically.

Because $C_q$, $R_q$, and $F_q$ are independent of $w$, every coefficient in Eq.~\eqref{eq:size} is affine in $w$. Increasing $w$ from $0.05$ to $0.10$ and $0.20$ shifts the first negative even size of the four-gate circuit from $L=20$ to $10$ and $6$, and by $w=0.20$ both bulk sublattices are individually negative. The full weight window permitting a size reversal is bounded by the zeros of $Z_\infty^{\four}(w)$ and $Z^{\four}(4,w)$ and spans $w\in(0.00515,0.2297)$ at these angles, as plotted in Fig.~\ref{fig:local}(d) and derived in Appendix~\ref{app:size}, whereas the bulk mean $Z_\infty^{\two}(w)$ of the two-gate circuit remains positive throughout.

\subsection{Equal total error weight}

Comparing the two compilations at a common per-gate weight $w$ assigns twice as much total single-qubit error weight outside the bonds to the four-gate sequence. To test whether the sign flip reflects the total error rate alone, we assign weight $2w$ to each of the two gates in the direct sequence while keeping the bond implementation fixed, so that both circuits carry total local weight $4w$ per site and kick outside the bonds.

Let $D^a_{q,j}$ denote the response to a Pauli-$a$ fault acting on site $q$ immediately after the ideal transverse rotation and before the final longitudinal rotation in kick $j$. Because $p_X=p_Y$, the channel in Eq.~\eqref{eq:noise} commutes with any $z$ rotation, allowing every local error channel to be shifted to this common point; conjugation by $H$ simply swaps the $X$ and $Z$ error rates while leaving $p_Y$ unchanged. Exactly two channels in the four-gate sequence undergo this swap, so subtracting the two first-order slopes gives
\begin{equation}
 S_{\four}-S_{\two}
 =2w\,\frac{\eta-1/2}{1+\eta}
 \sum_{q,j}\bigl(D^X_{q,j}-D^Z_{q,j}\bigr).
 \label{eq:diff}
\end{equation}
This identity holds at any number of kicks for the two sequences in Fig.~\ref{fig:circuit}. The difference vanishes identically under isotropic noise ($\eta=1/2$), whereas in the dephasing limit ($\eta\to\infty$) it directly measures the contrast between transverse and longitudinal faults at the same stage of the ideal evolution.

At matched total local weight $4w=0.4$ (with bond rotations held at $0.1$), the bulk dephasing response is still $-1.057$ for four gates versus $+0.061$ for two. The same sign contrast persists at $\theta_J=0.29$, whereas raising $\theta_J$ to $0.31$ renders both bulk responses negative; replacing the Hadamard pair by a direct rotation therefore shifts the interaction-angle threshold at which the bulk response changes sign.

\section{Resolving a small response}
\label{sec:method}

\subsection{Truncation near a cancellation}

On the open $4\times4$ square, the positive dephasing response ($Z\simeq1.037$) opposes the transverse response ($T\simeq-39.30$) in the four-gate circuit, canceling the linear drift $\Delta m=m(p,\eta)-m(0,\eta)$ at $\eta^\ast\simeq37.89$ so that only the quadratic term $O(p^2)$ remains. Because any approximation error $\delta S$ in the first-order slope reintroduces a spurious linear term $p\,\delta S$, a seemingly small truncation error can easily overwhelm the true drift at small $p$.

\begin{figure*}[t]
\centering
\includegraphics[width=\textwidth]{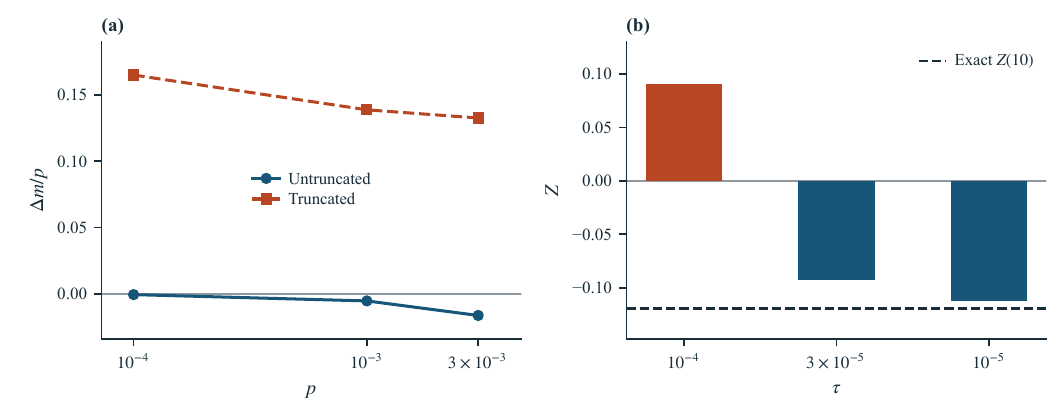}
\caption{\label{fig:drift}Truncation-induced sign errors in the three-kick four-gate circuit at $w=0.10$.
(a) Scaled drift $\Delta m/p$ of the staggered magnetization versus base error probability $p$ at the $4\times4$ cancellation bias $\eta^\ast\simeq37.89$, comparing untruncated Pauli propagation against an absolute coefficient cutoff of $10^{-4}$ with each calculation referenced to its own noiseless baseline.
(b) Pure-dephasing response $Z$ on the open $10\times10$ square versus the uniform support-weighted cutoff $\tau$ applied in all three kicks, compared against the exact local-neighborhood prediction $Z(10)$ (dashed line).}
\end{figure*}

Coefficient truncation has been used successfully to approximate circuit expectation values in Clifford perturbation theory~\cite{Begusic2025CPT}. Related work explores adaptive operator bases and hybrid error mitigation to reduce truncation costs~\cite{PinedaJimenez2026,Eddins2026}. Figure~\ref{fig:drift}(a) illustrates this failure by comparing untruncated Pauli propagation against an expansion that discards small coefficients after each rotation, with each curve referenced to its own noiseless baseline. At $p=10^{-4}$ the exact drift is approximately $-5.2\times10^{-8}$, whereas the truncated calculation yields $+1.7\times10^{-5}$ despite retaining over $99.9\%$ of the squared Pauli-coefficient norm in the noiseless evolution. Across 27 combinations of truncation rule, threshold, and base error probability for this circuit at $\eta^\ast$, the truncated drift has the wrong sign in 17 cases, whereas 108 analogous comparisons at four biases away from cancellation show zero sign errors, as detailed in Appendix~\ref{app:numerics}. Preserving the operator norm of $\hat m$ provides no control over a delicate cancellation between its noise derivatives.

On the $10\times10$ square, truncation corrupts even the linear response itself. In Fig.~\ref{fig:drift}(b), a uniform cutoff $\tau=10^{-4}$ turns the estimated $Z$ positive, which paired with a negative $T$ would falsely imply a cancellation bias near $560$ where the exact local calculation gives $Z<0$. We therefore bound the truncation error in the slope directly to determine whether the estimated derivatives support a positive zero.

\subsection{Using the first kick exactly}

In backward Pauli propagation~\cite{Rall2019,Rudolph2026}, we evolve the observable alongside its two noise derivatives in the Pauli-string basis $\{P\}$, tracking coefficients $c_P$ and $\dot c_{P,\alpha}$ ($\alpha=T,Z$) with $\dot c_{P,\alpha}=0$ at readout. Passing each error location in reverse chronological order adds the local channel action on the current observable into the derivative vector before conjugating both operators by the ideal gate.

Rather than expanding all the way back to the input state, we halt propagation after completing kicks $M$ through 2, when the operators act on the output of kick 1. Whenever the initial state is a computational-basis product state, and hence an eigenstate of the diagonal first Ising layer, the state after kick 1 remains an exact product state with single-spin Bloch vectors
\begin{equation}
 \bm r_q=\sigma_q
 \begin{pmatrix}
 \sin\theta_x\sin\theta_z\\
 -\sin\theta_x\cos\theta_z\\
 \cos\theta_x
 \end{pmatrix},
 \label{eq:bloch}
\end{equation}
whose expectation value on any Pauli string $P$ factorizes as $r(P)=\prod_{q\in\supp(P)} r_{q,P_q}$. A single Pauli error anywhere inside kick 1 alters at most the signs of these Bloch components. In the bond layer it produces either a global phase or classical bit flips, while in the four-gate sequence the first Hadamard aligns each spin along $x$ and the second maps the equatorial plane into the $yz$ plane, preserving the component magnitudes at every error location. The exact first-kick derivative $\dot r_\alpha(P)$ therefore takes a closed combinatorial form derived in Appendix~\ref{app:readout}.

Applying the product rule to the boundary between kicks 1 and 2 yields the estimator
\begin{equation}
 \widetilde S_\alpha=\sum_P
 \left[\dot c_{P,\alpha}r(P)+c_P\dot r_\alpha(P)\right],
 \label{eq:contraction}
\end{equation}
with $S_T=T$ and $S_Z=Z$. Here the first term captures all errors in kicks 2 through $M$ and the second incorporates every first-kick error location for each retained Pauli string, avoiding any backward expansion or truncation inside kick 1. (If the initial state is entangled or the first interaction layer is non-diagonal in the computational basis, such as a fermionic hopping layer, the kick-1 output is no longer a product state and one reverts to full-circuit propagation with the state-independent bound below.)

\subsection{Bounding the discarded response}

Bounding the influence of individual error channels within a causal cone is also relevant to lightcone-based error mitigation~\cite{Eddins2024}. Here the quantity to be bounded is the error in the response derivative induced by discarding Pauli coefficients. A Pauli string discarded during backward propagation can shift the final slope in two ways: a dropped derivative coefficient $\dot d_{kP,\alpha}$ alters the slope by at most $|\dot d_{kP,\alpha}|$, while a dropped observable coefficient $d_{kP}$ can still generate derivative weight at every earlier error location inside its backward light cone, with each Pauli error changing the expectation of a norm-one operator by at most two.

Let $W_k(P)$ denote the total weight of all distinct earlier error locations in the backward causal cone of string $P$ at truncation step $k$, and let $d_{kP}$ and $\dot d_{kP,\alpha}$ denote the discarded observable and derivative coefficients (set to zero for retained terms). For the estimator in Eq.~\eqref{eq:contraction}, exact-arithmetic propagation of every discarded term, derived in Appendix~\ref{app:proof}, yields the deterministic truncation bound
\begin{align}
 |S_\alpha-\widetilde S_\alpha| &\le B_\alpha,\nonumber\\
 B_\alpha&=\sum_{k,P}\left(
 |\dot d_{kP,\alpha}|+2 W_k(P)|d_{kP}|\right),
 \label{eq:bound}
\end{align}
where the sum runs only over truncations in kicks 2 through $M$, though the causal weights $W_k(P)$ still include all earlier locations in kick 1. Because the proof uses only linearity between consecutive truncations, Eq.~\eqref{eq:bound} applies directly to the coefficients actually discarded even under state- or norm-dependent adaptive thresholds.

For comparison, one may instead propagate through kick 1 and truncate there as well. Applying Eq.~\eqref{eq:bound} across all $M$ kicks produces a state-independent bound, while weighting any kick-1 truncations by the known intermediate product state produces a tighter product-state bound for the same truncated estimate; exact first-kick contraction via Eq.~\eqref{eq:contraction} eliminates kick-1 truncations altogether.

At any fixed bias $\eta$, the combined slope bound is $B=(B_T+\eta B_Z)/(1+\eta)$, which fixes the sign whenever $B<|\widetilde S|$ and guarantees a relative error below $20\%$ whenever $B<|\widetilde S|/6$ (since $|S|\ge|\widetilde S|-B$). Moreover, whenever the separate intervals $[T_-,T_+]$ and $[Z_-,Z_+]$ satisfy $T_+<0<Z_-$, they strictly bracket the linear-response cancellation bias,
\begin{equation}
 \frac{-T_+}{Z_+}\le\eta^\ast\le\frac{-T_-}{Z_-},
 \label{eq:root}
\end{equation}
independently of the higher-order finite-$p$ curvature.

\section{Response on finite lattices}
\label{sec:results}

\begin{figure*}[t]
\centering
\includegraphics[width=\textwidth]{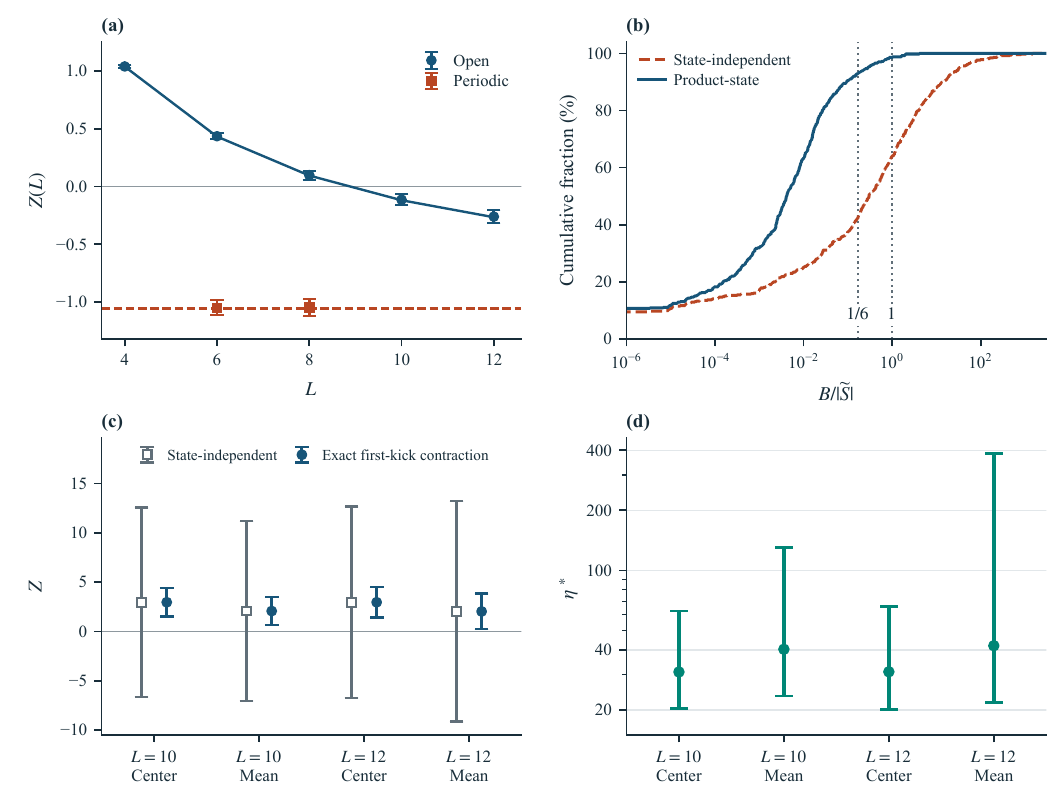}
\caption{\label{fig:intervals}Response intervals across lattice geometries and circuit depths; all error bars represent deterministic truncation bounds, with floating-point roundoff controlled separately as described in Appendix~\ref{app:numerics}.
(a) Three kicks at $(0.30,0.35,0.15)$: spatial mean $Z(L)$ versus side length $L$ from Pauli propagation with the product-state bound on open and periodic squares, compared with the exact local prediction for open boundaries (solid curve) and its bulk limit $Z_\infty$ (dashed line).
(b) Cumulative fraction of the 504 completed 16-spin comparisons whose bound ratio $B/|\widetilde S|$ falls below the horizontal axis under the state-independent and product-state bounds, with dotted vertical lines marking the $20\%$ ($1/6$) and sign ($1$) thresholds.
(c) Five kicks at $(0.12,0.15,0.06)$: dephasing response $Z$ intervals for the central spin (Center) and spatial mean (Mean) on $10\times10$ and $12\times12$ open squares under the state-independent bound versus exact first-kick contraction.
(d) Five-kick truncation-bounded brackets for the cancellation bias $\eta^\ast$ from Eq.~\eqref{eq:root} after exact first-kick contraction, with circles marking $-\widetilde T/\widetilde Z$.}
\end{figure*}

\subsection{Removing the boundary}

A direct test of the boundary mechanism is to close the lattice into a torus. On an even periodic square with $L\ge6$, every radius-two neighborhood is identical to the bulk diamond, so the local theory predicts $Z(L)=Z_\infty$ at $M=3$. We test this prediction by propagating the global staggered magnetization through all three kicks with truncation confined to kick 1 and bounded by the product-state bound.

As shown in Fig.~\ref{fig:intervals}(a), switching from open to periodic boundaries flips the sign of $Z(L)$ on both the $6\times6$ and $8\times8$ lattices, with both periodic intervals tightly bracketing the bulk value $-1.057$. On open boundaries, the truncation-bounded intervals remain strictly positive through $L=8$ despite the small signal, and lie strictly below zero at $L=10$ (between $-0.164$ and $-0.066$). Because the transverse response is negative at every size shown, the open $8\times8$ square admits a positive cancellation bias whereas the $10\times10$ square does not, confirming that the apparent zero in Fig.~\ref{fig:drift}(b) was a truncation artifact.

\subsection{Accuracy on small lattices}

Numerical tests on 16 spins separate the benefits of tightening the first-kick bound from eliminating first-kick expansion altogether. Keeping a first-kick cutoff across 44 circuits spanning multiple angle triples and initial spin configurations described in Appendix~\ref{app:numerics}, the state-independent bound resolves the slope within $20\%$ in 213 of the 504 completed comparisons, whereas Fig.~\ref{fig:intervals}(b) shows that the product-state bound raises that count to 468 and fixes the sign in 497 cases. Across all 468 cases passing the $20\%$ criterion, the worst-case relative error against exact state-vector calculations is just $0.84\%$. Twenty-four additional four-kick energy comparisons in this test set exceeded the memory budget under full-circuit expansion.

Exact first-kick contraction also resolves signals too small for truncated propagation. For the \Neel{} state after four kicks at the original angles on a $4\times4$ lattice, a first-kick cutoff of $10^{-5}$ leaves $\widetilde Z\simeq0.0366\pm0.0947$, straddling zero, whereas untruncated exact first-kick contraction yields $Z\simeq0.03064$ alongside $T\simeq-53.82$, establishing a positive cancellation bias near $\eta^\ast\simeq1.76\times10^3$.

Because Eq.~\eqref{eq:contraction} evaluates each Pauli string independently at the kick-1 boundary, strings entering the second Ising layer can be streamed and summed in disjoint groups rather than stored simultaneously, as detailed in Appendix~\ref{app:numerics}. At four kicks and zero truncation on $4\times4$, this grouped contraction lowers peak resident memory for the magnetization from $14.47$ to $0.166$~GiB and completes the corresponding four-kick energy calculations at $0.70$~GiB after full storage hit the memory guard.

\subsection{Five kicks on open squares}

To probe a deeper regime where exact neighborhood summation is out of reach, we examine a slower rotation per kick, $(\theta_J,\theta_x,\theta_z)=(0.12,0.15,0.06)$, and measure the \Neel{} pattern after five kicks, where a central spin couples to a radius-four light cone of 41 spins. As plotted in Fig.~\ref{fig:intervals}(c) and listed in Table~\ref{tab:m5}, applying exact first-kick contraction with a support-weighted cutoff $\tau=10^{-8}$ in kicks 2 through 5 establishes $Z>0$ alongside $T<0$ for both the central spin and the spatial mean on $10\times10$ and $12\times12$ open squares. Every case therefore admits a positive cancellation bias, as shown in Fig.~\ref{fig:intervals}(d), although the small lower bound on $Z$ for the $12\times12$ mean ($Z_-\simeq0.23$) still leaves $\eta^\ast$ broadly bracketed between $22$ and $383$.

Whereas the full-circuit state-independent bound straddles zero in all four five-kick cases, exploiting the first-kick product state already resolves every sign; eliminating the residual first-kick truncation via Eq.~\eqref{eq:contraction} trims the bound by only a further $0.7$--$1.5\%$ because the uncertainty is now dominated by later kicks where the forward state is entangled. Advancing to six kicks at the same angles on the $12\times12$ lattice expands the bound on the central spin to $2.8$ times the estimated signal, leaving the sign unresolved.

\section{Discussion and Conclusion}

At fixed circuit depth, the finite-size behavior of a local noise response can be far simpler than its sensitivity to gate compilation. After three kicks, the spatial mean on an open square follows exactly from counting four local neighborhood classes, and removing the boundary reverses the sign of the dephasing response without changing the angles, noise model, or spin count. In finite-size digital quantum simulations, a positive noise drift observed on a small open patch can therefore coexist with, and mask, a negative bulk response at the same microscopic parameters.

Gate decomposition acts through a local mechanism. A phase flip between two Hadamard gates acts as a transverse fault in the logical basis, producing contributions of the same sign on both sublattices that overwhelm the near-canceling two-qubit contributions in the bulk. This explains why replacing the Hadamard pair with a direct $R_x$ rotation reverses the bulk sign even at matched total single-qubit error weight. Equation~\eqref{eq:diff} separates this sensitivity into a noise-anisotropy prefactor and a dynamical contrast between transverse and longitudinal faults; translating that relation to a specific bias-preserving platform requires replacing the idealized independent post-gate channel with the device's actual error axes and gate correlations, which require device-level characterization~\cite{Erhard2019,Chen2023}.

Near a cancellation between transverse and dephasing slopes, small numerical truncation errors can fabricate a spurious sign reversal or zero-drift bias. When a circuit starts from a computational-basis eigenstate of a diagonal first interaction layer, contracting the exact first-kick product state eliminates first-kick truncation error, which dominates the 16-spin benchmarks, and yields truncation bounds tight enough to resolve both the three-kick boundary crossover and the five-kick positive response on 100 and 144 spins, with floating-point roundoff checked separately in Appendix~\ref{app:numerics}. Circuits with entangled inputs or non-diagonal first layers fall back to the full-circuit state-independent bound, and extending deterministic sign bounds to deeper evolution will require tightening truncation bounds on operators acting on entangled intermediate states.

\begin{acknowledgments}
The authors acknowledge the computing facilities of the Basic Science Department, Wuchang Shouyi College. This research received no specific grant from any funding agency in the public, commercial, or not-for-profit sectors.
\end{acknowledgments}

\section*{Data and code availability}
The numerical data, simulation code, and figure-generation scripts supporting this work are openly available on Zenodo~\cite{shen_2026_25384725}.

\appendix
\section{Weight dependence of the size crossover}
\label{app:size}

Substituting the local contributions of Eq.~\eqref{eq:decomp} into the site count of Eq.~\eqref{eq:count} for the four-gate circuit at the three-kick angles of Sec.~\ref{sec:model} gives, to the precision shown,
\begin{align}
 Z_\infty(w)&\simeq 0.057386-11.142077w,\nonumber\\
 a(w)&\simeq8.700958+13.407355w,\nonumber\\
 b(w)&\simeq-6.326694-3.342981w .
 \label{eq:coeffs}
\end{align}
These coefficients also follow directly from the interior of the $6\times6$ square together with the spatial means at $L=4$ and $6$: the $4\times4$ lattice consists solely of corner blocks ($Z_{\mathrm{cor}}=Z(4)$), the four interior sites at $L=6$ fix $Z_\infty$, and Eq.~\eqref{eq:count} determines the remaining strip sum $Z_{\mathrm{out}}+Z_{\mathrm{in}}$, with the direct $L=8$ sums in Fig.~\ref{fig:local}(c) serving as an independent consistency check.

Because both $a(w)$ and $4a(w)+2b(w)$ are positive for all $w\ge0$, the continuous extension of Eq.~\eqref{eq:size} has negative derivative $-(aL+2b)/L^3<0$ for every $L\ge4$. The sequence over even $L$ therefore reverses from positive to negative if and only if $Z^{\four}(4)>0>Z_\infty^{\four}$. Together with $Z^{\four}(4,w)\simeq1.837207-7.999175w$, this fixes the crossover window $w\in(0.00515,0.2297)$ shaded in Fig.~\ref{fig:local}(d); above the upper endpoint both $Z^{\four}(4)$ and $Z_\infty^{\four}$ are negative. By contrast, when the bond rotation and both local gates share weight $w$ in the two-gate circuit, $Z_\infty^{\two}(w)\simeq0.057386+0.020348w$ remains positive throughout.

\section{First-kick response and truncation error}
\label{app:readout}

\subsection{Single-error expectations}

For the four-gate implementation, write $c_\nu=\cos\theta_\nu$ and $s_\nu=\sin\theta_\nu$. Suppressing the common initial sign $\sigma_q$, the ideal single-spin Bloch vector evolves across the local gates of kick 1 (starting immediately after the first Hadamard) through
\begin{align*}
 (1,0,0)&\ \longrightarrow\ (c_x,s_x,0)\\
 &\ \longrightarrow\ (0,-s_x,c_x)\\
 &\ \longrightarrow\ (s_xs_z,-s_xc_z,c_x).
\end{align*}
Each Pauli fault reverses the two Bloch components orthogonal to its axis. Because at most one of the two components mixed by each $z$ rotation is nonzero immediately before that rotation, every single fault preserves the magnitudes of all three Bloch components through the remainder of kick 1, including at intermediate checkpoints.

Let $N_\alpha(P)$ denote the total weight of first-kick error locations that flip the sign of $r(P)$ (counting $X$ and $Y$ faults with weight $1/2$ each in the transverse average). Then
\begin{equation}
 \dot r_\alpha(P)=-2N_\alpha(P)r(P),
 \label{eq:read}
\end{equation}
which vanishes automatically whenever $r(P)=0$. Among the four local gates, a dephasing error at either of the first two locations reverses the entire Bloch vector, whereas one at either of the last two reverses only its $x$ and $y$ components. Evaluating the $X$ and $Y$ average in the same manner yields the single-site local weights in $(X,Y,Z)$ order,
\begin{equation}
 \bm\mu_Z=w(4,4,2),\qquad
 \bm\mu_T=w(2,2,3),
\end{equation}
whose sum over $q\in\supp(P)$ gives the local contribution to $N_\alpha(P)$.

In the first Ising bond layer, a $Z$ error introduces only an unobservable global phase, whereas an $X$ or $Y$ error flips a classical computational-basis bit. An error on the control output of the first CX propagates through the second CX and flips both $a$ and $b$, an error on the control output of the second CX flips only $a$, and faults on either target output or after the intervening $R_z(\theta_J)$ flip only $b$; all subsequent complete bonds preserve these bit-flip patterns. Setting $u_q=1$ for $q\in\supp(P)$ and $u_q=0$ otherwise, the bond contribution to $N_T(P)$ is therefore
\begin{equation}
 \sum_{a\to b}\bigl[u_a+(2+w)u_b+(u_a\oplus u_b)\bigr],
\end{equation}
where $\oplus$ denotes addition modulo two. For an intermediate checkpoint inside kick 1, only preceding error locations enter, with their bit flips propagated through any intervening CX gates and the Bloch-vector sequence truncated at the checkpoint.

\subsection{Propagation of discarded terms}
\label{app:proof}

For a Pauli fault $a$ at location $s$, define the superoperators $\mathcal L_{s,a}(A)=\hat a_s A\hat a_s-A$ and $\mathcal L_{s,T}=(\mathcal L_{s,X}+\mathcal L_{s,Y})/2$. Passing location $s$ in backward order updates the operator-derivative pair according to
\begin{equation}
 (A,\dot A_\alpha)\mapsto
 (A,\dot A_\alpha+w_s\mathcal L_{s,\alpha}(A)),
\end{equation}
followed by ideal gate conjugation on both entries. Indexing truncation steps by $k$ in backward order and letting $\mathcal U_k$ be the linear map composed from the ideal gates and derivative updates since step $k-1$, the discarded pair $d_k=\mathcal U_k\widetilde v_{k-1}-\widetilde v_k$ drives the exact-minus-retained error $e_k$ via
\begin{equation}
 e_k=\mathcal U_k e_{k-1}+d_k,\qquad e_0=0 .
\end{equation}
Unrolling this recurrence expresses the final error as the sum of all discarded pairs propagated by the remaining exact linear maps, requiring only linearity between consecutive truncations.

Denoting the forward expectation and derivative of string $P$ at cut $k$ by $r_k(P)$ and $\dot r_{k,\alpha}(P)$, contracting the propagated error at the input gives
\begin{equation}
 S_\alpha-\widetilde S_\alpha
 =\sum_{k,P}\left[\dot d_{kP,\alpha}r_k(P)
             +d_{kP}\dot r_{k,\alpha}(P)\right].
 \label{eq:discard}
\end{equation}
Because $|r_k(P)|\le1$ and $\|\mathcal L_{s,\alpha}(A)\|_\infty\le2\|A\|_\infty$ (vanishing whenever $s$ lies outside the causal past of $A$), we have $|\dot r_{k,\alpha}(P)|\le2W_k(P)$, where $W_k(P)$ is computed by tracking sets of past error locations on each wire, taking unions across each CX, and summing distinct weights over $\supp(P)$. Applying the triangle inequality to Eq.~\eqref{eq:discard} yields Eq.~\eqref{eq:bound}.

When kick 1 is also truncated at checkpoints $\mathcal C_1$ with sign-reversal weights $N_{k,\alpha}(P)$, substituting Eq.~\eqref{eq:read} replaces the kick-1 portion of the bound by
\begin{equation}
 \sum_{k\in\mathcal C_1,P}|r_k(P)|
 \bigl[|\dot d_{kP,\alpha}|+2 N_{k,\alpha}(P)|d_{kP}|\bigr],
\end{equation}
defining the product-state bound, while exact contraction via Eq.~\eqref{eq:contraction} leaves $\mathcal C_1$ empty without altering any later-kick terms.

\section{Numerical methods}
\label{app:numerics}

In backward propagation, CX and Hadamard conjugations act as signed permutations on Pauli strings; equal strings are merged and truncated immediately after each $R_z$ conjugation. For a coefficient vector $v$, the absolute, relative, and support-weighted rules discard entries below
\begin{equation}
 \tau,\qquad \tau\|v\|_2,\qquad
 \frac{\tau\|v\|_2}{\sqrt{\max(1,|\supp(P)|)}},
\end{equation}
respectively, using the physical support at the cut and applying the rule independently to each derivative column (with the support-weighted rule used unless noted otherwise). In the noiseless evolution, the retained squared norm fraction $f_{L_2}$ is the product of post- to pre-truncation squared-norm ratios across all cuts, since unitary conjugation preserves $\|v\|_2^2$ between cuts.

For Fig.~\ref{fig:drift}(a), we propagate the finite-$p$ Pauli channel directly at each $p$ (including $p=0$ for the baseline), using zero cutoff for the exact reference. The 27 comparisons at each bias span all three truncation rules, $\tau\in\{10^{-4},3\times10^{-5},10^{-5}\}$, and $p\in\{10^{-4},10^{-3},3\times10^{-3}\}$, with off-cancellation biases $\eta\in\{1/2,50,100,\infty\}$. In Fig.~\ref{fig:drift}(b), the uniform-cutoff calculation evaluates $Z$ directly at $\eta=\infty$ and infers $T$ from $\eta=1/2$ and $\infty$, whereas Fig.~\ref{fig:intervals}(a) propagates $T$ and $Z$ separately with $\tau=10^{-5}$ in kick 1 and zero elsewhere; periodic bonds are oriented along the positive coordinate directions modulo $L$.

The 16-spin benchmark in Fig.~\ref{fig:intervals}(b) spans four angle triples, $(0.20,0.40,0.10)$, $(0.35,0.30,0.20)$, $(0.50,0.35,0.05)$, and $(0.25,0.45,0.30)$, paired at $M=2,3$ with the polarized, \Neel{}, $x$-striped, and two fixed random spin patterns (integer bit masks 31010 and 54891, with bit 1 denoting spin down and sites indexed from zero along alternating rows from $(0,0)$), and at $M=4$ with the first two triples on the \Neel{} and striped states. Each of these 44 circuits is evaluated at $\eta\in\{1/2,50\}$ and the three first-kick cutoffs above (with zero later truncation) for both $\hat m$ and the energy density
\begin{equation}
 \hat E=\frac{\theta_J\sum_{\langle ab\rangle}\Zop_a\Zop_b
     +\sum_q(\theta_x\Xop_q+\theta_z\Zop_q)}
     {2n\,\delta t}
\end{equation}
with $\delta t=0.25$. Because all 24 four-kick energy combinations exceeded the memory budget under full expansion, the cumulative curves in Fig.~\ref{fig:intervals}(b) summarize the 504 completed cases out of 528.

For untruncated 16-spin calculations, strings entering the second Ising layer in backward order are partitioned by the subset of sites carrying $\Xop$ or $\Yop$. Because both complete diagonal Ising bonds and Pauli noise channels preserve this subset (even though intermediate CX gates alter it transiently), each group can be contracted independently via Eq.~\eqref{eq:contraction} and released immediately, yielding the memory reductions reported in Sec.~\ref{sec:results} for zero later cutoff. Across the separate $4\times4$ tests at the original angles ($M=2,3,4$, polarized and \Neel{} inputs, $\hat m$ and $\hat E$), these untruncated contractions agree with double-precision state-vector sums to within $4\times10^{-13}$.

In Fig.~\ref{fig:intervals}(c), the central spin sits at $(L/2,L/2)$ in zero-based coordinates; the state-independent, product-state, and six-kick runs share the same gate order, with $\tau=3\times10^{-6}$ in kick 1 (where truncated) and $\tau=10^{-8}$ earlier. Table~\ref{tab:m5} lists the five-kick estimates and truncation-bounded brackets plotted in Figs.~\ref{fig:intervals}(c) and \ref{fig:intervals}(d). All contractions use compensated summation cross-checked against balanced-tree summation; standard forward roundoff estimates~\cite{Higham2002} remain far below $B_Z$ and $B_T$ on the large-scale runs, so the deterministic intervals account for all discarded coefficients well within their reported precision.

\begin{table}[t]
\caption{\label{tab:m5}Five-kick response estimates and deterministic bounds on $L\times L$ open squares at $(\theta_J,\theta_x,\theta_z)=(0.12,0.15,0.06)$ and $\tau=10^{-8}$ in kicks 2--5, corresponding to Figs.~\ref{fig:intervals}(c) and \ref{fig:intervals}(d). Here $B_Z^{\mathrm{ind}}$ is the full-circuit state-independent bound, while $\widetilde Z\pm B_Z$, $\widetilde T\pm B_T$, and the resulting $\eta^\ast$ bracket use exact first-kick contraction.}
\begin{ruledtabular}
\begin{tabular}{cccccc}
$L$ & Obs. & $B_Z^{\mathrm{ind}}$ & $\widetilde Z\pm B_Z$ & $\widetilde T\pm B_T$ & $\eta^\ast$ range \\
\hline
10 & Center & $9.60$ & $2.953\pm1.465$ & $-91.60\pm1.53$ & $[20.4,\,62.6]$ \\
10 & Mean   & $9.11$ & $2.061\pm1.413$ & $-83.09\pm1.48$ & $[23.5,\,130.4]$ \\
12 & Center & $9.69$ & $2.953\pm1.544$ & $-91.77\pm1.61$ & $[20.0,\,66.2]$ \\
12 & Mean   & $11.18$ & $2.023\pm1.796$ & $-84.88\pm1.88$ & $[21.7,\,383.3]$ \\
\end{tabular}
\end{ruledtabular}
\end{table}

\bibliography{refs}

@article{Lloyd1996,
  author  = {Lloyd, Seth},
  title   = {Universal quantum simulators},
  journal = {Science},
  volume  = {273},
  pages   = {1073--1078},
  year    = {1996},
  doi     = {10.1126/science.273.5278.1073}
}

@article{Georgescu2014,
  author  = {Georgescu, I. M. and Ashhab, S. and Nori, Franco},
  title   = {Quantum simulation},
  journal = {Rev. Mod. Phys.},
  volume  = {86},
  pages   = {153--185},
  year    = {2014},
  doi     = {10.1103/RevModPhys.86.153}
}

@article{Smith2019,
  author        = {Adam Smith and M. S. Kim and Frank Pollmann and Johannes Knolle},
  title         = {Simulating quantum many-body dynamics on a current digital quantum computer},
  journal       = {npj Quantum Inf.},
  volume        = {5},
  pages         = {106},
  year          = {2019},
  doi           = {10.1038/s41534-019-0217-0}
}

@article{Kim2023,
  author  = {Kim, Youngseok and Eddins, Andrew and Anand, Sajant and Wei, Ken Xuan and van den Berg, Ewout and Rosenblatt, Sami and Nayfeh, Hasan and Wu, Yantao and Zaletel, Michael and Temme, Kristan and Kandala, Abhinav},
  title   = {Evidence for the utility of quantum computing before fault tolerance},
  journal = {Nature},
  volume  = {618},
  pages   = {500--505},
  year    = {2023},
  doi     = {10.1038/s41586-023-06096-3}
}

@article{Ippoliti2021,
  author        = {Matteo Ippoliti and Kostyantyn Kechedzhi and Roderich Moessner and S. L. Sondhi and Vedika Khemani},
  title         = {Many-body physics in the {NISQ} era: Quantum programming a discrete time crystal},
  journal       = {PRX Quantum},
  volume        = {2},
  pages         = {030346},
  year          = {2021},
  doi           = {10.1103/PRXQuantum.2.030346}
}

@article{Mi2022,
  author        = {Xiao Mi and Matteo Ippoliti and Chris Quintana and Ami Greene and Zijun Chen and Jonathan Gross and others},
  title         = {Time-crystalline eigenstate order on a quantum processor},
  journal       = {Nature},
  volume        = {601},
  pages         = {531--536},
  year          = {2022},
  doi           = {10.1038/s41586-021-04257-w}
}

@article{Eckstein2024,
  author        = {Timo Eckstein and Refik Mansuroglu and Piotr Czarnik and Jian-Xin Zhu and Michael J. Hartmann and Lukasz Cincio and Andrew T. Sornborger and Zo{\"e} Holmes},
  title         = {Large-scale simulations of {Floquet} physics on near-term quantum computers},
  journal       = {npj Quantum Inf.},
  volume        = {10},
  pages         = {84},
  year          = {2024},
  doi           = {10.1038/s41534-024-00866-1}
}

@article{Temme2017,
  author  = {Temme, Kristan and Bravyi, Sergey and Gambetta, Jay M.},
  title   = {Error mitigation for short-depth quantum circuits},
  journal = {Phys. Rev. Lett.},
  volume  = {119},
  pages   = {180509},
  year    = {2017},
  doi     = {10.1103/PhysRevLett.119.180509}
}

@article{LiBenjamin2017,
  author  = {Li, Ying and Benjamin, Simon C.},
  title   = {Efficient variational quantum simulator incorporating active error minimization},
  journal = {Phys. Rev. X},
  volume  = {7},
  pages   = {021050},
  year    = {2017},
  doi     = {10.1103/PhysRevX.7.021050}
}

@article{vandenBerg2023,
  author  = {van den Berg, Ewout and Minev, Zlatko K. and Kandala, Abhinav and Temme, Kristan},
  title   = {Probabilistic error cancellation with sparse {Pauli--Lindblad} models on noisy quantum processors},
  journal = {Nat. Phys.},
  volume  = {19},
  pages   = {1116--1121},
  year    = {2023},
  doi     = {10.1038/s41567-023-02042-2}
}

@article{Cai2023,
  author  = {Cai, Zhenyu and Babbush, Ryan and Benjamin, Simon C. and Endo, Suguru and Huggins, William J. and Li, Ying and McClean, Jarrod R. and O'Brien, Thomas E.},
  title   = {Quantum error mitigation},
  journal = {Rev. Mod. Phys.},
  volume  = {95},
  pages   = {045005},
  year    = {2023},
  doi     = {10.1103/RevModPhys.95.045005}
}

@article{Strikis2021,
  author        = {Armands Strikis and Dayue Qin and Yanzhu Chen and Simon C. Benjamin and Ying Li},
  title         = {Learning-based quantum error mitigation},
  journal       = {PRX Quantum},
  volume        = {2},
  pages         = {040330},
  year          = {2021},
  doi           = {10.1103/PRXQuantum.2.040330}
}

@article{Bultrini2023,
  author        = {Daniel Bultrini and Max Hunter Gordon and Piotr Czarnik and Andrew Arrasmith and M. Cerezo and Patrick J. Coles and Lukasz Cincio},
  title         = {Unifying and benchmarking state-of-the-art quantum error mitigation techniques},
  journal       = {Quantum},
  volume        = {7},
  pages         = {1034},
  year          = {2023},
  doi           = {10.22331/q-2023-06-06-1034}
}

@article{Vovrosh2021,
  author        = {Joseph Vovrosh and Kiran E. Khosla and Sean Greenaway and Christopher Self and M. S. Kim and Johannes Knolle},
  title         = {Simple mitigation of global depolarizing errors in quantum simulations},
  journal       = {Phys. Rev. E},
  volume        = {104},
  pages         = {035309},
  year          = {2021},
  doi           = {10.1103/PhysRevE.104.035309}
}

@article{Takagi2022,
  author        = {Ryuji Takagi and Suguru Endo and Shintaro Minagawa and Mile Gu},
  title         = {Fundamental limits of quantum error mitigation},
  journal       = {npj Quantum Inf.},
  volume        = {8},
  pages         = {114},
  year          = {2022},
  doi           = {10.1038/s41534-022-00618-z}
}

@article{Quek2024,
  author        = {Yihui Quek and Stilck Fran{\c c}a, Daniel and Sumeet Khatri and Johannes Jakob Meyer and Jens Eisert},
  title         = {Exponentially tighter bounds on limitations of quantum error mitigation},
  journal       = {Nat. Phys.},
  volume        = {20},
  pages         = {1648--1658},
  year          = {2024},
  doi           = {10.1038/s41567-024-02536-7}
}

@article{Aliferis2008,
  author  = {Aliferis, Panos and Preskill, John},
  title   = {Fault-tolerant quantum computation against biased noise},
  journal = {Phys. Rev. A},
  volume  = {78},
  pages   = {052331},
  year    = {2008},
  doi     = {10.1103/PhysRevA.78.052331}
}

@article{Puri2020,
  author  = {Puri, Shruti and St-Jean, Lucas and Gross, Jonathan A. and Grimm, Alexander and Frattini, Nicholas E. and Iyer, Pavithran S. and Krishna, Anirudh and Touzard, Steven and Jiang, Liang and Blais, Alexandre and Flammia, Steven T. and Girvin, S. M.},
  title   = {Bias-preserving gates with stabilized cat qubits},
  journal = {Sci. Adv.},
  volume  = {6},
  pages   = {eaay5901},
  year    = {2020},
  doi     = {10.1126/sciadv.aay5901}
}

@article{Gautier2023,
  author        = {Ronan Gautier and Mazyar Mirrahimi and Alain Sarlette},
  title         = {Designing high-fidelity {Zeno} gates for dissipative cat qubits},
  journal       = {PRX Quantum},
  volume        = {4},
  pages         = {040316},
  year          = {2023},
  doi           = {10.1103/PRXQuantum.4.040316}
}

@article{Reglade2024,
  author  = {R{\'e}glade, Ulysse and Bocquet, Adrien and Gautier, Ronan and Cohen, Joachim and Marquet, Antoine and Albertinale, Emanuele and Pankratova, Natalia and Hall{\'e}n, Mattis and Rautschke, Felix and Sellem, Lev-Arcady and Rouchon, Pierre and Sarlette, Alain and Mirrahimi, Mazyar and Campagne-Ibarcq, Philippe and Lescanne, Rapha{\"e}l and Jezouin, S{\'e}bastien and Leghtas, Zaki},
  title   = {Quantum control of a cat qubit with bit-flip times exceeding ten seconds},
  journal = {Nature},
  volume  = {629},
  pages   = {778--783},
  year    = {2024},
  doi     = {10.1038/s41586-024-07294-3}
}

@article{Tindall2024,
  author  = {Tindall, Joseph and Fishman, Matthew and Stoudenmire, E. Miles and Sels, Dries},
  title   = {Efficient Tensor Network Simulation of {IBM}'s {Eagle} Kicked {Ising} Experiment},
  journal = {PRX Quantum},
  volume  = {5},
  pages   = {010308},
  year    = {2024},
  doi     = {10.1103/PRXQuantum.5.010308}
}

@misc{Liao2023,
  author        = {Hai-Jun Liao and Kang Wang and Zong-Sheng Zhou and Pan Zhang and Tao Xiang},
  title         = {Simulation of {IBM}'s kicked {Ising} experiment with projected entangled pair operator},
  year          = {2023},
  eprint        = {2308.03082},
  archivePrefix = {arXiv},
  primaryClass  = {quant-ph},
  url           = {https://arxiv.org/abs/2308.03082}
}

@article{Begusic2024,
  author  = {Begu{\v s}i{\'c}, Tomislav and Gray, Johnnie and Chan, Garnet Kin-Lic},
  title   = {Fast and converged classical simulations of evidence for the utility of quantum computing before fault tolerance},
  journal = {Sci. Adv.},
  volume  = {10},
  pages   = {eadk4321},
  year    = {2024},
  doi     = {10.1126/sciadv.adk4321}
}

@article{BegusicChan2025,
  author  = {Begu{\v s}i{\'c}, Tomislav and Chan, Garnet Kin-Lic},
  title   = {Real-Time Operator Evolution in Two and Three Dimensions via Sparse {Pauli} Dynamics},
  journal = {PRX Quantum},
  volume  = {6},
  pages   = {020302},
  year    = {2025},
  doi     = {10.1103/PRXQuantum.6.020302}
}

@article{Shao2024,
  author  = {Shao, Yuguo and Wei, Fuchuan and Cheng, Song and Liu, Zhengwei},
  title   = {Simulating noisy variational quantum algorithms: A polynomial approach},
  journal = {Phys. Rev. Lett.},
  volume  = {133},
  pages   = {120603},
  year    = {2024},
  doi     = {10.1103/PhysRevLett.133.120603}
}

@article{Schuster2025,
  author  = {Schuster, Thomas and Yin, Chao and Gao, Xun and Yao, Norman Y.},
  title   = {A polynomial-time classical algorithm for noisy quantum circuits},
  journal = {Phys. Rev. X},
  volume  = {15},
  pages   = {041018},
  year    = {2025},
  doi     = {10.1103/xct1-7kf2}
}

@article{Angrisani2026,
  author  = {Angrisani, Armando and Mele, Antonio A. and Rudolph, Manuel S. and Cerezo, M. and Holmes, Zo{\"e}},
  title   = {Simulating quantum circuits with arbitrary local noise using {Pauli} propagation},
  journal = {PRX Quantum},
  volume  = {7},
  pages   = {020313},
  year    = {2026},
  doi     = {10.1103/fb28-wlv2}
}

@article{GonzalezGarcia2025,
  author        = {Guillermo Gonz{\'a}lez-Garc{\'i}a and J. Ignacio Cirac and Rahul Trivedi},
  title         = {{Pauli} path simulations of noisy quantum circuits beyond average case},
  journal       = {Quantum},
  volume        = {9},
  pages         = {1730},
  year          = {2025},
  doi           = {10.22331/q-2025-05-05-1730}
}

@article{Akila2016,
  author        = {M. Akila and D. Waltner and B. Gutkin and T. Guhr},
  title         = {Particle-time duality in the kicked {Ising} spin chain},
  journal       = {J. Phys. A: Math. Theor.},
  volume        = {49},
  pages         = {375101},
  year          = {2016},
  doi           = {10.1088/1751-8113/49/37/375101}
}

@article{Bertini2018,
  author        = {Bruno Bertini and Pavel Kos and Toma{\v z} Prosen},
  title         = {Exact spectral form factor in a minimal model of many-body quantum chaos},
  journal       = {Phys. Rev. Lett.},
  volume        = {121},
  pages         = {264101},
  year          = {2018},
  doi           = {10.1103/PhysRevLett.121.264101}
}

@article{McKay2017,
  author        = {David C. McKay and Christopher J. Wood and Sarah Sheldon and Jerry M. Chow and Jay M. Gambetta},
  title         = {Efficient {$Z$} gates for quantum computing},
  journal       = {Phys. Rev. A},
  volume        = {96},
  pages         = {022330},
  year          = {2017},
  doi           = {10.1103/PhysRevA.96.022330}
}

@article{Wallman2016,
  author        = {Joel J. Wallman and Joseph Emerson},
  title         = {Noise tailoring for scalable quantum computation via randomized compiling},
  journal       = {Phys. Rev. A},
  volume        = {94},
  pages         = {052325},
  year          = {2016},
  doi           = {10.1103/PhysRevA.94.052325}
}

@article{Hashim2021,
  author        = {Akel Hashim and Ravi K. Naik and Alexis Morvan and Jean-Loup Ville and Bradley Mitchell and John Mark Kreikebaum and Marc Davis and Ethan Smith and Costin Iancu and Kevin P. O'Brien and Ian Hincks and Joel J. Wallman and Joseph Emerson and Irfan Siddiqi},
  title         = {Randomized compiling for scalable quantum computing on a noisy superconducting quantum processor},
  journal       = {Phys. Rev. X},
  volume        = {11},
  pages         = {041039},
  year          = {2021},
  doi           = {10.1103/PhysRevX.11.041039}
}

@article{Harper2020,
  author        = {Robin Harper and Steven T. Flammia and Joel J. Wallman},
  title         = {Efficient learning of quantum noise},
  journal       = {Nat. Phys.},
  volume        = {16},
  pages         = {1184--1188},
  year          = {2020},
  doi           = {10.1038/s41567-020-0992-8}
}

@article{Flammia2020,
  author        = {Steven T. Flammia and Joel J. Wallman},
  title         = {Efficient estimation of {Pauli} channels},
  journal       = {ACM Trans. Quantum Comput.},
  volume        = {1},
  pages         = {1--32},
  year          = {2020},
  doi           = {10.1145/3408039}
}

@article{Bravyi2006,
  author        = {S. Bravyi and M. B. Hastings and F. Verstraete},
  title         = {{Lieb--Robinson} bounds and the generation of correlations and topological quantum order},
  journal       = {Phys. Rev. Lett.},
  volume        = {97},
  pages         = {050401},
  year          = {2006},
  doi           = {10.1103/PhysRevLett.97.050401}
}

@article{Nahum2018,
  author        = {Adam Nahum and Sagar Vijay and Jeongwan Haah},
  title         = {Operator spreading in random unitary circuits},
  journal       = {Phys. Rev. X},
  volume        = {8},
  pages         = {021014},
  year          = {2018},
  doi           = {10.1103/PhysRevX.8.021014}
}

@misc{Tran2023,
  author        = {Minh C. Tran and Kunal Sharma and Kristan Temme},
  title         = {Locality and error mitigation of quantum circuits},
  year          = {2023},
  eprint        = {2303.06496},
  archivePrefix = {arXiv},
  primaryClass  = {quant-ph},
  url           = {https://arxiv.org/abs/2303.06496}
}

@article{Begusic2025CPT,
  author        = {Tomislav Begu{\v s}i{\'c} and Kasra Hejazi and Garnet Kin-Lic Chan},
  title         = {Simulating quantum circuit expectation values by {Clifford} perturbation theory},
  journal       = {J. Chem. Phys.},
  volume        = {162},
  pages         = {154110},
  year          = {2025},
  doi           = {10.1063/5.0269149}
}

@misc{PinedaJimenez2026,
  author        = {Jonnathan Pineda-Jim{\'e}nez and Mario Collura},
  title         = {{Pauli} propagation in adaptive local frames},
  year          = {2026},
  eprint        = {2611.11647},
  archivePrefix = {arXiv},
  primaryClass  = {quant-ph},
  url           = {https://arxiv.org/abs/2611.11647}
}

@misc{Eddins2026,
  author        = {Andrew Eddins and Caleb Johnson and Alberto Baiardi and Francesco Tacchino and Ewout van den Berg and Roy Elkabetz and Vinay Tripathi and Swarnadeep Majumder and Max Rossmannek and Liran Shirizly and Abhinav Kandala},
  title         = {Computing noise-canceling observables via {Pauli} propagation},
  year          = {2026},
  eprint        = {2606.20441},
  archivePrefix = {arXiv},
  primaryClass  = {quant-ph},
  url           = {https://arxiv.org/abs/2606.20441}
}

@article{Rall2019,
  author        = {Patrick Rall and Daniel Liang and Jeremy Cook and William Kretschmer},
  title         = {Simulation of qubit quantum circuits via {Pauli} propagation},
  journal       = {Phys. Rev. A},
  volume        = {99},
  pages         = {062337},
  year          = {2019},
  doi           = {10.1103/PhysRevA.99.062337}
}

@article{Rudolph2026,
  author        = {Manuel S. Rudolph and Tyson Jones and Yanting Teng and Armando Angrisani and Zo{\"e} Holmes},
  title         = {{Pauli} propagation: A computational framework for simulating quantum systems},
  journal       = {PRX Quantum},
  volume        = {7},
  pages         = {032001},
  year          = {2026},
  doi           = {10.1103/6vd7-l9bn}
}

@misc{Eddins2024,
  author        = {Andrew Eddins and Minh C. Tran and Patrick Rall},
  title         = {Lightcone shading for classically accelerated quantum error mitigation},
  year          = {2024},
  eprint        = {2409.04401},
  archivePrefix = {arXiv},
  primaryClass  = {quant-ph},
  url           = {https://arxiv.org/abs/2409.04401}
}

@article{Erhard2019,
  author        = {Alexander Erhard and Joel J. Wallman and Lukas Postler and Michael Meth and Roman Stricker and Esteban A. Martinez and Philipp Schindler and Thomas Monz and Joseph Emerson and Rainer Blatt},
  title         = {Characterizing large-scale quantum computers via cycle benchmarking},
  journal       = {Nat. Commun.},
  volume        = {10},
  pages         = {5347},
  year          = {2019},
  doi           = {10.1038/s41467-019-13068-7}
}

@article{Chen2023,
  author        = {Senrui Chen and Yunchao Liu and Matthew Otten and Alireza Seif and Bill Fefferman and Liang Jiang},
  title         = {The learnability of {Pauli} noise},
  journal       = {Nat. Commun.},
  volume        = {14},
  pages         = {52},
  year          = {2023},
  doi           = {10.1038/s41467-022-35759-4}
}

@book{Higham2002,
  author    = {Higham, Nicholas J.},
  title     = {Accuracy and Stability of Numerical Algorithms},
  edition   = {2nd},
  publisher = {SIAM},
  address   = {Philadelphia, PA},
  year      = {2002},
  doi       = {10.1137/1.9780898718027}
}

@dataset{shen_2026_25384725,
  author       = {Shen, Long Hui and Jin, Fang Zhou},
  title        = {Data and code for: Boundary and gate dependence of the dephasing response in kicked {Ising} circuits},
  month        = dec,
  year         = {2026},
  publisher    = {Zenodo},
  doi          = {10.5281/zenodo.25384725},
  url          = {https://doi.org/10.5281/zenodo.25384725},
  note         = {{Zenodo}}
}
\end{document}